\documentclass[14pt]{article}
\usepackage{srcltx}
\usepackage{cite} 
\usepackage{comment}
\usepackage[T2A]{fontenc}
\usepackage[utf8]{inputenc}
\usepackage[english]{babel}
\usepackage{graphicx}
\usepackage{subcaption}
\usepackage{amsmath,amsfonts,amssymb,amsthm,mathtools} 
\usepackage{booktabs}
\usepackage{cancel}
\usepackage{xcolor}
\begin{document}

\title{Rotating Stars in the Uniform Density Approximation}

\author{G. S. Bisnovatyi-Kogan \footnote{{Space Research Institute, Russian Academy of Sciences, Moscow, 117997 Russia,};
{Moscow Institute of Physics and Technology, Dolgoprudny, Moscow oblast, 141700 Russia}},
E. A. Patraman \footnote{{Space Research Institute, Russian Academy of Sciences, Moscow, 117997 Russia,};
{Moscow Institute of Physics and Technology, Dolgoprudny, Moscow oblast, 141700 Russia}}}

\maketitle

\begin{abstract}
       Models of rotating stars are calculated in the approximation of a uniform density distribution. The
star is considered to be a rigidly rotating spheroid. For an approximate consideration of homogeneous isentropic
stars, a variational method was used, on the basis of which the points of loss of stability of the stars were
calculated. The study of the equilibrium and stability of stars was conducted taking into account the small
effects of general relativity (GR). The critical entropy values of a rotating star, depending on the stellar mass,
differ from those for the spherically symmetric non-rotating case considered earlier by no more than 33$\%$.
This value is obtained for the ellipsoidal axis ratio of $k = c/a = 0.668$, corresponding to the limiting rigid-body
rotation velocity of a polytropic star with $n = 3$. The critical parameters and lifetimes of rotating supermassive
stars have been calculated analytically. Stabilization due to rotation results in pair production ceasing
to play a role in the loss of stability.
            \bigskip

\end{abstract}

\section{INTRODUCTION}
When studying the structure of white dwarfs, it was
discovered that their equilibrium is possible only for
masses that do not exceed a certain limit \cite{stoner}, which is
known as the Chandrasekhar limit \cite{chandra1}. For non-rotating,
fully degenerate cold white dwarfs (T = 0) in the Newtonian approximation the limiting mass is equal
to $M = \frac{5.75 M_{\odot}}{\mu^2}$, where $\mu$ - average number of baryons
per electron. For carbon-oxygen chemical composition this limit is equal to  $\approx 1.46\, M_\odot$.  Mestel \cite{mestel}, and
Hartle and Sharp \cite{hartle}
noted that this limit applies only
to spherically symmetric configurations without rotation.

When rotation is taken into account, the limiting mass of a star increases because centrifugal force reduces the effective gravitational attraction and thus helps maintain hydrodynamic equilibrium. The question of the role of rotation in increasing the maximum
mass of a white dwarf has been studied in many papers, both for rigid  \cite{ anand, james, roxburg, geroyannis, ruffini, boshkaev} and differential rotation \cite{ostriker1, ostriker2, ostriker3, durisen}. Models of rotating neutron stars have been investigated
in many papers \cite{wilson, bonazzola, butterworth, ipser, eriguchi, CST1, CST2, CST3, BSS}. For the stiffest
equations of state, the increase in the limiting mass
of a uniformly rotating neutron star is about $20 \%$ \cite{CST1, CST2, CST3}. 

In this work, a uniform density distribution is
assumed to be given to study the limiting (critical) parameters of rigidly rotating stars. The configurations
under consideration are assumed to be isentropic.
Under the influence of rotation, the star deviates from
spherical symmetry, taking the shape of an oblate
spheroid. Determination of critical parameters of stars
in the mass range $ 2< \frac{M}{M_{\odot}} < 10^3$ is carried out
using the variational principle.

In this paper, the uniform density approximation is
used to simplify the definition of the density profile,
which allows us to obtain analytical expressions for its
gravitational and rotational energy (see also \cite{bk98}). In
this case, the equation of state in the range of temperatures
and densities is $10^9< T < 10^{10} K$, $10^5< \rho < 10^{10} \frac{\text{г}}{\text{см}^3}$  was taken from calculations in work \cite{nadezhin}. 

  The results of this work, presented in figures and
tables, made it possible to determine \cite{bk,bkp25} the
dependence of critical entropy $S_{cr}(M)$, density $\rho_{cr}(M)$, and temperatures $T_{cr}(M)$ from the mass in the
mass range from $ 2< \frac{M}{M_{\odot}} < 10^5$. For supermassive
stars of uniform density, analytical expressions were found for the mass dependence of the critical parameters  $\rho_{cr}, S_{cr}$ as well as for the stellar lifetime. Stabilization due to rotation leads
to the fact that pair production ceases to play a role in
the loss of stability.

 A rigidly rotating star is limited by the Keplerian
rotation limit, at which the centrifugal force at the
equator balances the gravitational attraction. A further
increase in angular velocity leads to the outflow of matter from the surface in the region of the star’s
equator. An increase in the total angular momentum is
accompanied by an increase in the flattening of the
star. When critical flattening is reached, the equatorial
mass outflow begins. In our approximation, equilibrium
homogeneous models of rotating stars formally
exist at an oblateness significantly exceeding the
Kepler limit  \cite{tassoul}. In reality, the increase in the flattening
of an equilibrium star may be associated with differential
rotation in which the angular velocity decreases
with radius. To determine the critical parameters for the onset of collapse in uniformly rotating stars, we
used numerical calculations for polytropic stars \cite{james}. For maximally rotating models with different values of the polytropic index $n$, these calculations give the ratio $k=c/a$ of the polar to the equatorial semi-axis.      

\section{PROPERTIES OF MACLAURIN SPHEROIDS}

When considering a rotating star, we assume that its
shape and gravitational potential correspond to the
parameters of an incompressible, uniformly rotating
Maclaurin spheroid with semi-axes $a = b > c$, where $c$ - semi-axis of rotation. 

The equation of a spheroid is
\begin{equation}
    \frac{x^2 + y^2}{a^2} + \frac{z^2}{c^2} = 1
\end{equation}

At angular velocity $\Omega$ and constant density $\rho$, mass $M$ and total angular momentum $J$ of spheroid are related
to the angular velocity and the values of the semi-axes
by formulas \cite{landau}

\begin{eqnarray}
\label{2}
    M = \frac{4\pi}{3} a^2c \rho, \quad \quad J = \frac{2}{5}Ma^2\Omega
\end{eqnarray}
The gravitational energy of a homogeneous spheroid is \cite{landau}
\begin{equation}
\label{3}
    U_g = -\frac{3GM^2}{5a} \frac{\arccos k}{\sqrt{1 - k^2}}, \quad \text{где} \quad k = \frac{c}{a} < 1
\end{equation}
 For $k=1$, when the star is spherically symmetric, equation \eqref{3} defines the well-known formula for the gravitational
energy of a homogeneous sphere: $U_g = -  \frac{3GM^2}{5R}$ \cite{chandrasekhar}. 

The rotational energy of a spheroid is written as $U_{rot} = \frac{1}{2}J\Omega$. Taking into account the second expression
in \eqref{2}, we obtain the rotational energy of the
spheroid in the form
\begin{equation}
\label{4}
    U_{rot}  = \frac{5}{4}\frac{J^2}{Ma^2}
\end{equation} 
For the Maclaurin spheroid, the equilibrium equation
holds \cite{eqfig}
\begin{equation}
\label{eq5}
     \frac{\Omega^2}{\rho} = 2\pi G  \Big(\frac{k(1+2k^2)}{(1-k^2)^{3/2}}\arccos k - \frac{3k^2}{1-k^2}\Big) = 2\pi G f(k)
 \end{equation}

\section{VARIATIONAL PRINCIPLE}
To calculate the critical parameters of rotating
stars, the variational principle is applied to a uniform
density distribution. 

The total energy of the star, taking into account
small GR effects, is written as
 \begin{equation}
     \varepsilon = U_{g} + U_{rot} + E_TM + \varepsilon_{\rm GR}, 
 \end{equation}
where $U_g$ and $U_{rot}$ are determined by Eqs. \eqref{3}, \eqref{4}, respectively; $E_T$ is the internal energy of a unit of mass; $\varepsilon_{\rm GR}$ - is the correction for GR for a star of uniform density,
calculated in \cite{bkp}, using the results of \cite{zeld2},and
equal to $\varepsilon_{\rm GR} = -1.982 \frac{G^2}{c^2}M^{7/3}\rho^{2/3}$. When the GR
effects are small and the flattening is moderate, we use
the expression for this correction calculated in \cite{bkp} for a homogeneous sphere.

 Express the major semi-axis of the spheroid $a$ from \eqref{2} through the flattening parameter $k$ in the form 

\begin{equation}
\label{a}
    a = \Big(\frac{3}{4\pi}\Big)^{1/3}\frac{M^{1/3}}{(k\rho)^{1/3}}
\end{equation}

Taking into account \eqref{a}, the gravitational energy of a
spheroid is written as 
\begin{eqnarray}
\label{eq8}
    U_g = -\frac{3}{5}\frac{GM^2}{a}\frac{\arccos k}{\sqrt{1-k^2}} = -\frac{3}{5} \Big(\frac{4\pi}{3}\Big)^{1/3}GM^{5/3}\rho^{1/3}k^{1/3}\frac{\arccos k}{\sqrt{1-k^2}} = -\frac{3}{5} \Big(\frac{4\pi}{3}\Big)^{1/3}GM^{5/3}\rho^{1/3}g(k)
\end{eqnarray}
The rotational energy of a spheroid, taking into
account equation \eqref{a}, takes the form  
\begin{eqnarray}
    U_{rot} = \frac{5}{4}\frac{J^2}{Ma^2} = \frac{5}{4} \Big(\frac{4\pi}{3}\Big)^{2/3}J^2M^{-5/3}k^{2/3}\rho^{2/3}  
\end{eqnarray}

The total angular momentum is found by substituting
Eqs. \eqref{eq5} and \eqref{a} into expression \eqref{2},it is written as

\begin{equation}
\label{J}
    J = \frac{2}{5}\Big(\frac{4\pi}{3}\Big)^{-2/3}\frac{M^{5/3}}{(k \rho )^{2/3}}\Omega
\end{equation}

Write the total energy of the spheroid using the parameter  $k$ in the form
\begin{eqnarray}
    \varepsilon = E_TM + \frac{5}{4} \Big(\frac{4\pi}{3}\Big)^{2/3}J^2M^{-5/3}k^{2/3}\rho^{2/3}  -\frac{3}{5} \Big(\frac{4\pi}{3}\Big)^{1/3}GM^{5/3}\rho^{1/3}g(k) - 1.982 \frac{G^2}{c^2}M^{7/3}\rho^{2/3}
    \label{epsilon}
\end{eqnarray} 
The equilibrium state and the stability condition of a
star approximated by uniform density are defined as
the first and second derivatives, respectively, of the
total energy $\varepsilon$ by density $\rho^{1/3}$ \cite{kosmog}, with the conserved
total angular momentum $J$, mass $M$, entropy $S$, and
assuming the flattening parameter  $k$ is constant:  

\begin{eqnarray}
\label{eq11}
    3MP\rho^{-4/3} + \frac{5}{2}\Big(\frac{4\pi}{3}\Big)^{2/3}J^2M^{-5/3}k^{2/3}\rho^{1/3}  -\frac{3}{5} \Big(\frac{4\pi}{3}\Big)^{1/3}GM^{5/3}g(k) -3.964\frac{G^2}{c^2}M^{7/3}\rho^{1/3} = 0, \\
 \label{eq12}   
    9MP\rho^{-5/3}(\gamma - 4/3) + \frac{5}{2}\Big(\frac{4\pi}{3}\Big)^{2/3}J^2M^{-5/3}k^{2/3} - 3.964\frac{G^2}{c^2}M^{7/3} > 0, \qquad 
\gamma=\biggl(\frac{\partial\ln P}{\partial\ln\rho}\biggr)_S.
\end{eqnarray}

In our model, assuming a constant flattening
parameter $k$ is an additional approximation. In the
variations under consideration, it is assumed that the
shape of the rotating configuration is preserved. Thus,
the analysis is limited to the stability of a given spheroidal
configuration with a given $k$,and does not cover
modes associated with changing its shape. This is
analogous to the fact that in the same analysis of the
stability of a non-rotating star, its spherical shape is
considered to be preserved.

The star is considered isentropic, therefore to solve
the system \eqref{eq11}-\eqref{eq12} knowledge of functions $P(\rho, T), \gamma(\rho, T)$ along isentropes over a wide
range of densities and temperatures is
required. Pressure-density
relationship $P(\rho)$ for various isentropes was obtained
in the work \cite{bkp25} in the form of tables. The equation of
state at high densities and temperatures used in the
article \cite{bkp25},  was taken from the work \cite{nadezhin}. It accounts
for the relativistic degeneracy of electrons and positrons,
the production of pairs and photons, $\beta -$processes
at nuclear equilibrium in this mixture with  {$Fe^{56}$}, including the first seven excited levels, $He^{4}$, $p, n$. At
lower densities and temperatures, it was assumed, similarly
to \cite{bk},
that the dissociation of iron is suppressed
and iron remains the only element present.

In this paper, the uniform density approximation is
used to simplify the definition of the density profile,
which allows us to obtain analytical expressions for its
gravitational and rotational energies. In this case, the
thermodynamic properties of the matter are calculated
using the physical equation of state \cite{nadezhin}. In mechanics,
the density profiling method is widely used and is known as the “Galerkin method.” The application of
this method to construct stellar models was done
in \cite{bk98}. 

\section{RESULTS}
To find the critical parameters of stars, it is
necessary to solve the system of equations \eqref{eq11}-\eqref{eq12}.  This is a rather cumbersome procedure, so to find the
critical parameters it is more convenient to substitute
relation \eqref{eq12}, which vanishes at the stability boundary,
into Eq. \eqref{eq11} and plot the curves $M(\rho)$ in a critical
state for each isentropy. 

Let us select in Eq. \eqref{eq12} the term containing the
total angular momentum:

\begin{equation}
\label{eq13}
     \frac{5}{2}\Big(\frac{4\pi}{3}\Big)^{2/3}J^2M^{-5/3}k^{2/3} = 3.964\frac{G^2}{c^2}M^{7/3} - 9MP\rho^{-5/3}(\gamma - 4/3)
\end{equation}

Substituting \eqref{eq13} into the equilibrium equation \eqref{eq11}, we obtain:

\begin{equation}
\label{equl}
3MP\rho^{-4/3} (\frac{5}{3} - \gamma)   -\frac{1}{5} \Big(\frac{4\pi}{3}\Big)^{1/3}GM^{5/3}g(k)  = 0
\end{equation}
Equation \eqref{equl} allows us to determine the analytical
dependence of the star’s critical mass on density $M(\rho)$ for a rotating star in the uniform density approximation:

\begin{equation}
\label{eq:M_rho}
    M = \Bigg( \frac{15 P \rho^{-4/3}(\frac{5}{3} - \gamma)}{\big(\frac{4 \pi}{3} \big)^{1/3} G g(k)}\Bigg)^{3/2}
\end{equation}

It is interesting to note that the correction for GR
disappears from the dependence $M(\rho)$. This result is
associated with the same dependence of the rotational
term with $J^2$ and correction for GR. After substituting
the stability condition into the equilibrium equation,
these contributions appear in the same combination
and are mutually exclusive, so there is no explicit GR
correction in \eqref{equl} and in the dependence \eqref{eq:M_rho}. In this
case, the influence of GR is preserved implicitly
through the stability condition itself and the position
of the critical configuration for a given $J$. 
Physically,
this is due to the fact that the Newtonian rotational
energy corresponds to a non-relativistic gas with an
adiabatic index $\gamma = 5/3$, and depends on the density in
the same way as the post-Newtonian correction for
GR \cite{bk67}.

For polytropic models, the values $k_{cr}(n)$, limited by
the Kepler limit, were found in \cite{james} for different values
of the polytropic index $n$, based on numerical calculations.
The limiting parameters of equilibrium configurations
corresponding to this limit for uniformly rotating
polytropic stars are given in Table \ref{tab1}. 

For the polytropic
index $n=3$ in the work \cite{james} the value of the parameter $k_{cr}$ is not given. In this regard, this value was
obtained by extrapolation based on the numerical
results presented in Table \ref{tab1} using spline approximation.
The resulting value is $k_{cr} = 0.668$ and is presented
in Table \ref{tab1}.

 \color{black}

\begin{table}[!ht]
\centering
    \caption{Critical (according to Kepler) parameters of rotating
configurations for various polytropes; 
    $\rho_c$ is the central density of a polytropic star \cite{james}.}
 \label{tab1}
\begin{tabular}{|l|l|l|l|l|}
\hline
    $n$ & $\frac{\Omega^2}{8\pi G\rho_c} 10^2$ & $k_{cr}$  \\ \hline
    0.808   &   2.651    & 0.522    \\ \hline
    1   &   2.093  &  0.558\\ \hline
    1.5   &  1.091  &  0.615  \\ \hline
    2   &   0.540  &   0.643        \\ \hline
    2.5  &  0.248   &  0.657   \\ \hline
    3  &  0.0983   &   0.668      \\ \hline
      
\end{tabular}
\end{table}
According to \cite{james}, in polytropic models with  $n=0.808$ Kepler critical model coincides with the
bifurcation point $k_b$, when with increasing angular
velocity the stable model takes the form of a Jacobi
ellipsoid. For the Maclaurin spheroid in the case of an
incompressible fluid, the bifurcation point corresponds
to the oblateness parameter $k_b=0.582$ \cite{eqfig}.
    
For real stars, the loss of stability relative to collapse,
in Newtonian gravity, occurs \cite{bk} at the average
value of the adiabatic index

\begin{equation}
\overline\gamma=\biggl(\int_0^M\gamma\frac{p}{\rho}dm\biggr) \big /
\biggl(\int_0^M\frac{p}{\rho}dm\biggr)=\frac{4}{3}.
\end{equation}
Decrease $\gamma$ occurs in the central, hot regions of the
star, and in the shell, the mass of which can be more than half the mass of the star, the temperature does not
reach the value of the onset of dissociation of iron, and
the adiabatic index remains equal $\gamma=\frac{5}{3}$.

 Estimates of the influence of rotation on the values
of entropy at the critical point
 $S_{cr}$,
and medium density $\rho_{cr}$, depending on the mass of the isentropic star $M$, made on the basis of constructing curves $M(\rho)$ in a
critical state using formula \eqref{eq:M_rho} for a series of isentropes (see Figs. 1.1–1.4). The maxima of the curves correspond
to critical states where the star loses its stability\cite{kosmog}. All curves are plotted for the parameter value  $k = 0.668$.
\begin{figure}[h!]
    \centering
    \caption{Dependency graphs $M(\rho)$ in the isentropic model of uniform density at $k = 0.668$}
    \begin{subfigure}{0.47\textwidth}
      \includegraphics[width=\linewidth]{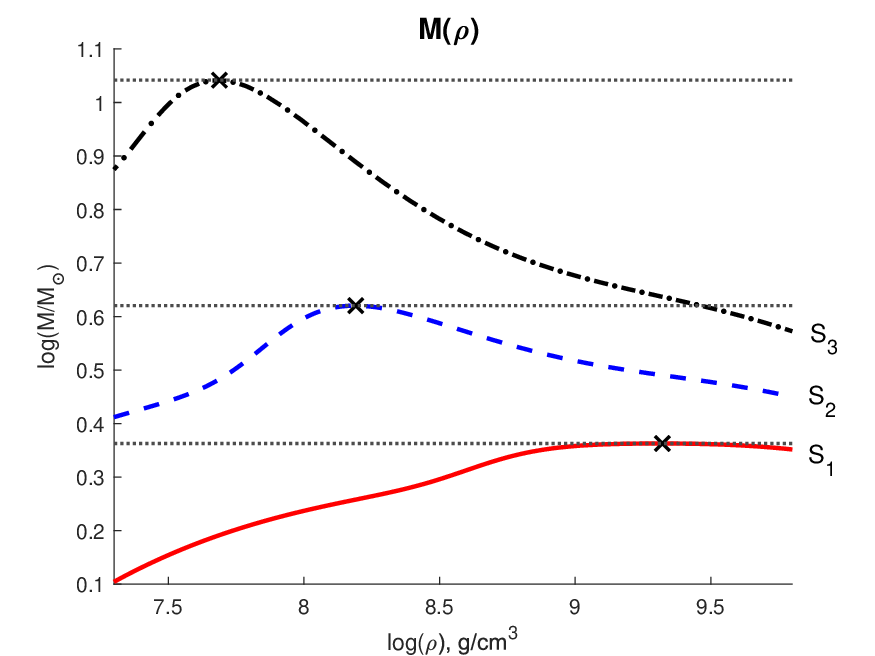}
        \\ 1.1 Dependency graphs $M(\rho)$ for various isentropes. Entropy is always
given in units $10^{10}$ erg/K/g. {Red, solid line corresponds to isentrope $S_{1} = 0.01 $; blue, dashed line - $S_{2} = 0.01585$; black, dashed-dotted - $S_{3} = 0.02512$. The black crosses mark the maxima corresponding to the critical state of the star, the dotted
horizontal lines are straight lines passing through the corresponding maxima.
        }
    \end{subfigure}
    \hfill
    \begin{subfigure}{0.47\textwidth}
        \includegraphics[width=\linewidth]{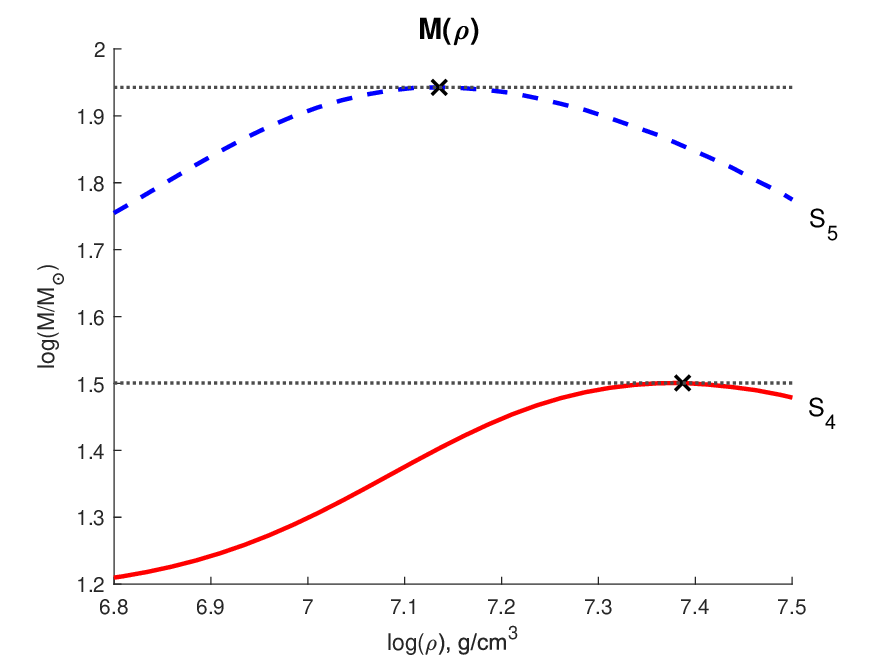}
        \\ 1.2 The same for isentropes $S_{4} = 0.03981$, $S_{5} = 0.0631 $.
    \end{subfigure}
    \begin{subfigure}{0.47\textwidth}
        \includegraphics[width=\linewidth]{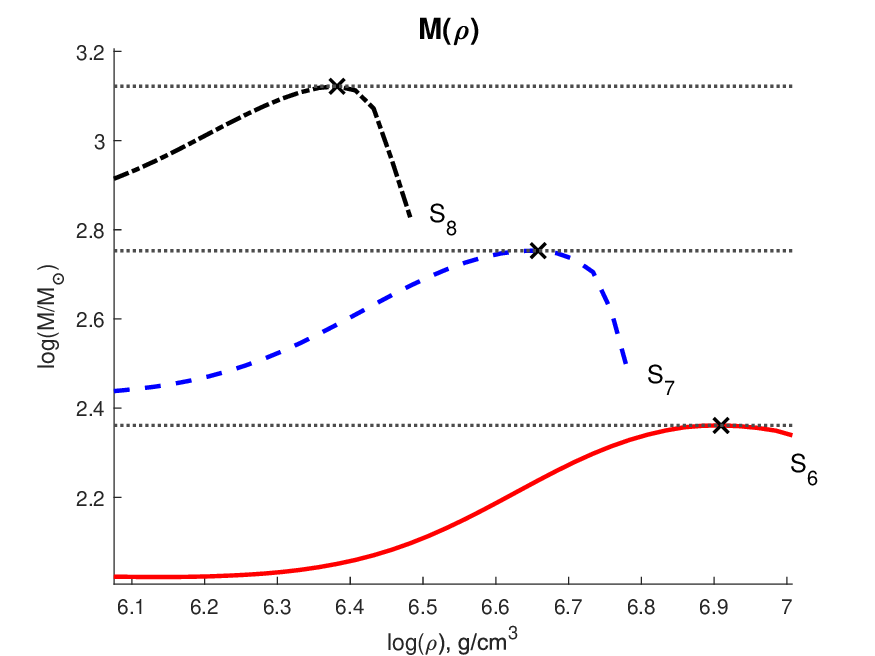}
        \\ 1.3 The same for isentropes $S_{6} = 0.1$, $S_{7} = 0.1585$, $S_{8} = 0.2512 $ .
    \end{subfigure}
    \hfill
    \begin{subfigure}{0.47\textwidth}
        \includegraphics[width=\linewidth]{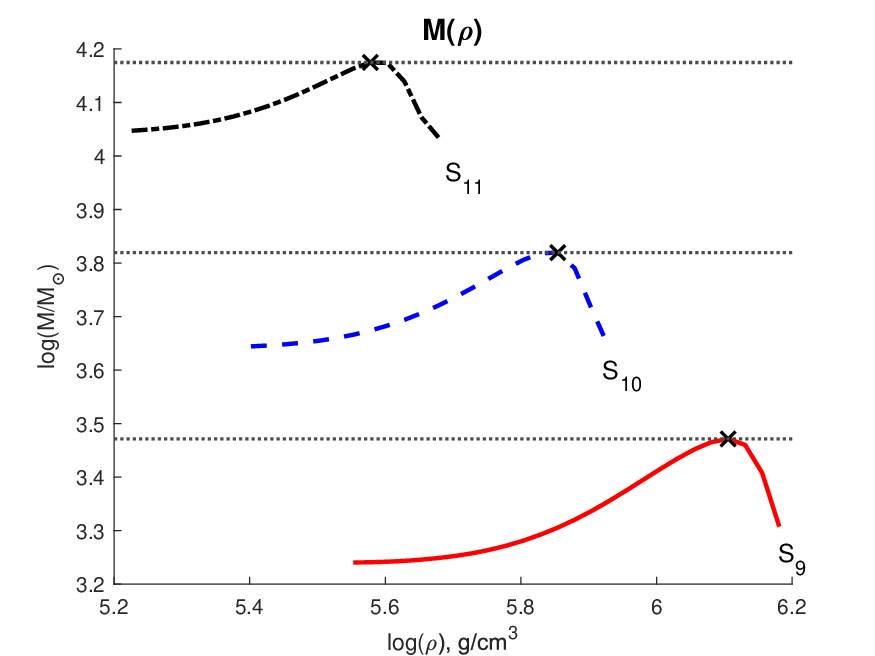}
        \\ 1.4 The same for isentropes $S_{9} = 0.3981$,  $S_{10} = 0.631 $, $S_{11} = 1 $.
    \end{subfigure}
\end{figure}

In Table \ref{tab2} critical values are given 
$S_{cr} , M_{cr} /M_{\odot}, \rho_{cr}$ for a homogeneous model at $k = 0.668$, $f(0.668) = 0.157$.
The same table also shows the critical values of
angular velocity $\Omega_{cr}$ and total angular momentum $J_{cr}$for each isentropy, as well as critical values of the equatorial $R_e$ and polar $R_p$ radii of the star. The angular
velocity was found from the expression $\Omega^2/2\pi G \rho_{cr} = f(k) = 0.157$. The total angular momentum was
found from formula \eqref{J}, using the critical parameters
of mass and density found from the maxima of the
curves $M(\rho)$. The equatorial radius was found from
formula \eqref{2} using the critical parameters of mass,
angular velocity and total angular moment. The polar
radius was found using the oblateness parameter $ k = R_p/R_e = 0.668$.   

\color{black}

\begin{table}[!ht]
    \centering
    \caption{Entropy dependence $S_{cr}$, critical density $\rho_{cr}$, critical temperature $T_{cr}$ polar radius $R_p$, equatorial radius $R_e$ and total angular momentum $J_{cr}$ from the mass of the star in homogeneous models}
    \label{tab2}
    \begin{tabular}{|l|l|l|l|l|l|l|l|l|l|}
    \hline
        $\frac{S_{cr}} {10^{10}},  erg/g \cdot K$ & $\frac{M_{cr}}{M_{\odot}}$ & $\frac{\rho_{cr}}{10^6}, g/cm^3 $ & $\frac{T_{cr}}{ 10^9}, K$ & $R_p, km$& $R_e, km$ &$\Omega_{cr}, rad/s $ &$\frac{J_{cr}} {10^{50}}, g\cdot cm^2/s$ \\ \hline
        
        0.01 & 2.3 & $2097$ & 8.25 &616.4& 922.8 & 11.75 & 1.85 \\ \hline
        0.01585 & 4.17 & 155 & 6.56& 1789.2 & 2678.4 & 3.2& 7.66\\ \hline
        0.02512 & 11 & 48.8 & 6.28 & 3635 & 5442 & 1.79  & 46.8\\ \hline
        0.03981 & 31.67 & 24.37& 6.27& 6517.6 & 9756.9 &1.27& 305.8 \\ \hline
        0.0631 & 87.6 & 13.6 & 6.25& 11095.6 & 16610.2 &0.95& 1835.9\\ \hline
        0.1 & 229.7 & 8.12 & 6.24 & 18198.5 & 27243.3 &0.73& 9979.2 \\ \hline
        0.1585 & 566.2 & 4.55& 6.13& 29812.4& 44629.3 &0.55& 49432.6 \\ \hline
        0.2512 & 1323.2 & 2.41& 5.91& 48910.4& 73219.2&  0.39&  $2.26 \cdot 10^5$\\ \hline
        0.3981 & 2960.4 & 1.28& 5.67& 79086.9 & 118393.6 &0.29& 9.62 $\cdot 10^5$\\ \hline
        0.631 & 6599.8 & 0.71 &5.5& 125290.7 &187560.9& 0.21& 4.03 $\cdot 10^6$\\ \hline
        1 & 14955 & 0.38 & 5.24& 203453
& 304570 & 0.16 & 1.75 $\cdot 10^7$\\ \hline
        
    \end{tabular}
\end{table}

\begin{figure}
     \centering
     \includegraphics[width=0.7\linewidth]{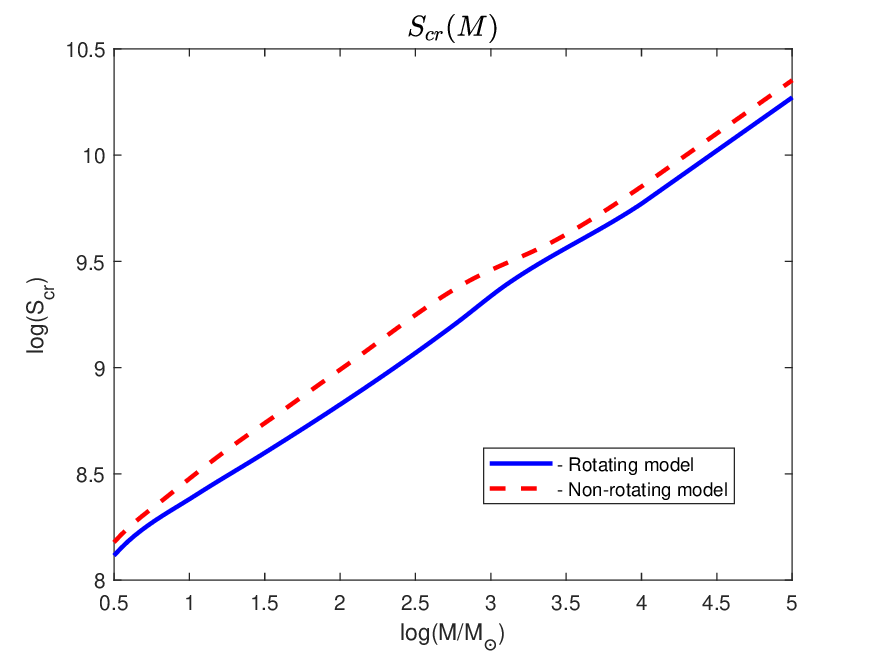}
     \caption{ Dependence of entropy on mass in a critical state $S_{cr}$(M) in the mass range from 2 to $10^5$ $M_{\odot}$ for two parameter values $k$.  The red dashed line corresponds to the
spherically symmetric model, $k = 1$ \cite{bkp}. The blue solid
line corresponds to $k = 0.668$ and is constructed based on
the results of Table \ref{tab2}.  }
     \label{fig:enter-label}
 \end{figure}

Based on interpolation of the data in Table \ref{tab2} the
dependence of critical entropy from mass was constructed over
the entire range of masses $S_{cr}(M)$ at k = 0.668, which
is shown in Fig. \ref{fig:enter-label}.
Figures 3 and 4 show the dependencies $\rho_{cr}(M)$ и $T_{cr}(M)$ respectively, in a wide range of masses. For
supermassive stars, constructing critical entropy $S_{cr}(M)$, density $\rho_{cr}(M)$, temperatures $T_{cr}(M)$ from the mass was done using the analytical
formulas obtained below (Subsection 5.3), Eqs. \eqref{rho_cr}-\eqref{S_cr} using $\mu = 56/27$ (iron).  

\color{black}

\begin{figure}[h!]
    \centering
    \caption{Dependence of density on mass in the critical state $\rho_{cr}(M)$ }
    \begin{subfigure}{0.6\textwidth}
      \includegraphics[width=\linewidth]{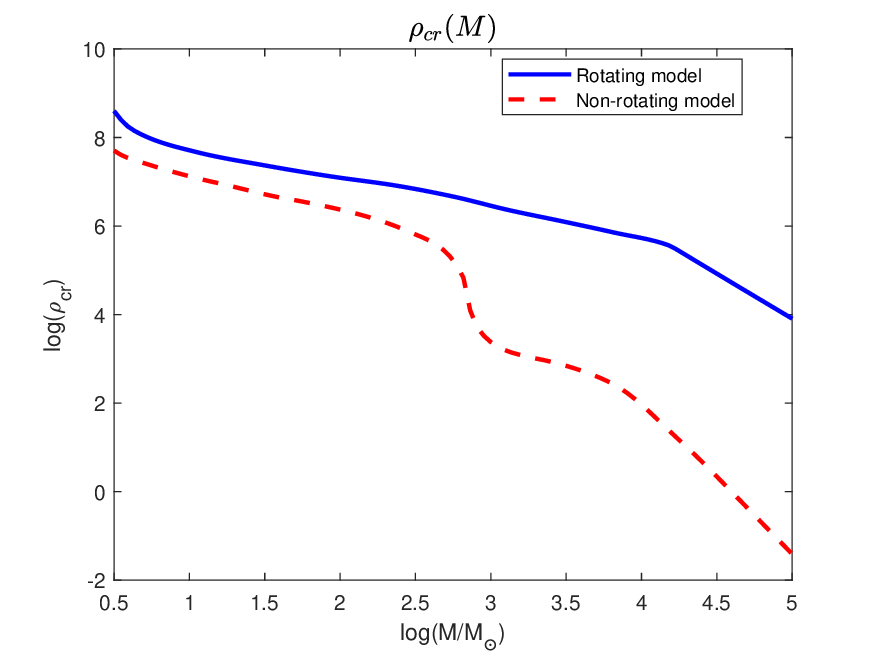}
        \\ 3.1 Dependence of density on mass in the  critical state $\rho_{cr}$(M) in the mass range from 2 to $10^5$ $M_{\odot}$.  The red dashed
line corresponds to a non-rotating spherically symmetric model, with $k = 1$,  \cite{bkp}. The blue solid line corresponds to $k = 0.668$, constructed based on the results of Table \ref{tab2}.
        
    \end{subfigure}
    \hfill
    \begin{subfigure}{0.6\textwidth}
        \includegraphics[width=\linewidth]{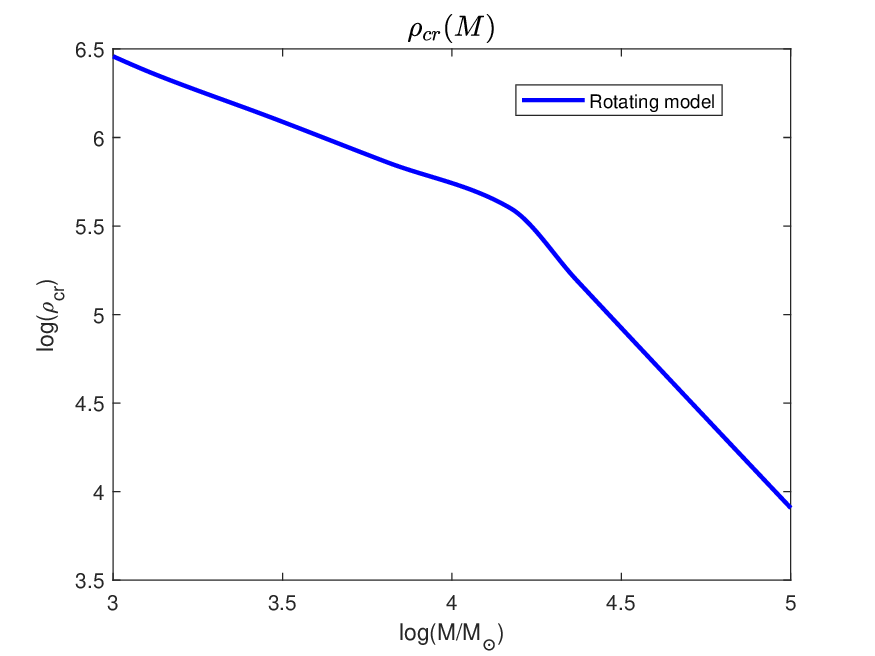}
        \\ 3.2 Dependence of density on mass in critical state $\rho_{cr}$(M) in the mass range from $10^3$ to $10^5$ $M_{\odot}$ for a rotating model (large scale).
    \end{subfigure}
\end{figure}

\begin{figure}[h!]
    \centering
    \caption{Dependence of temperature on mass in the critical state $T_{cr}(M)$ }
    \begin{subfigure}{0.6\textwidth}
      \includegraphics[width=\linewidth]{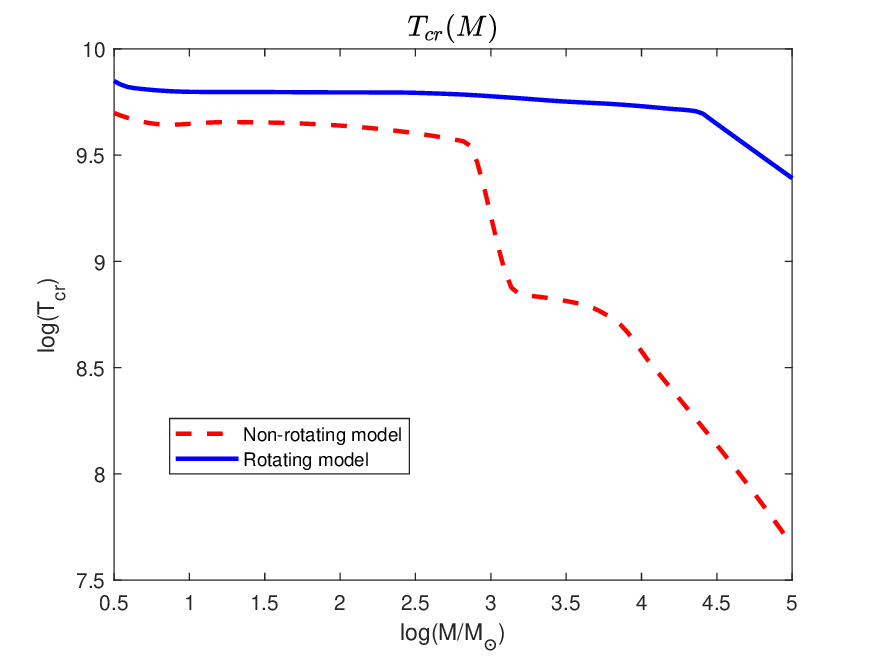}
        \\ 4.1 Temperature dependence on mass in the critical state $T_{cr}$(M) in the mass range from 2 to $10^5$ $M_{\odot}$.  The red dashed
line corresponds to a non-rotating spherically symmetric model, $k = 1$,\cite{bkp}. The blue solid line corresponds to $k = 0.668$, constructed
based on the results of Table \ref{tab2}.
        
    \end{subfigure}
    \hfill
    \begin{subfigure}{0.6\textwidth}
        \includegraphics[width=\linewidth]{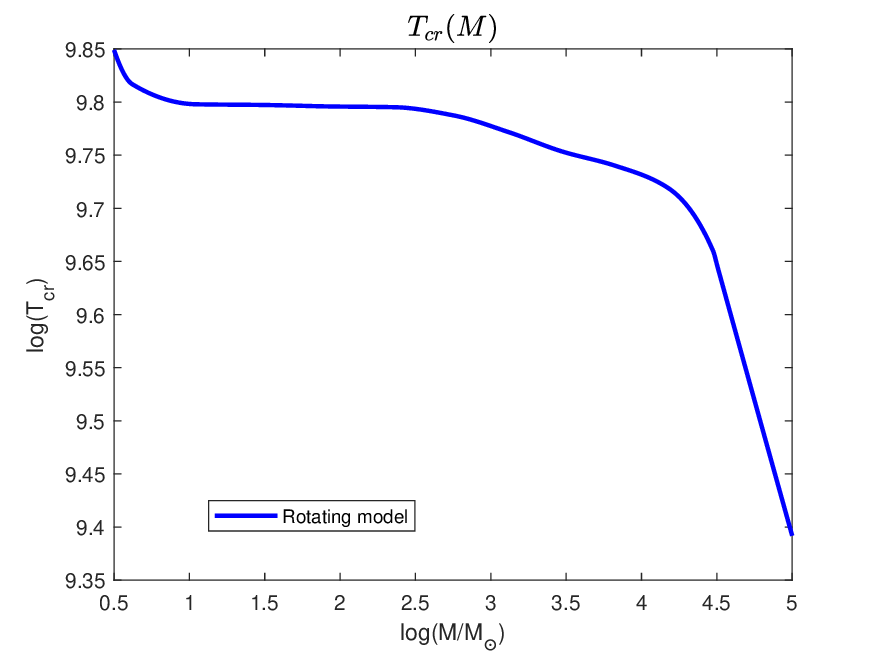}
        \\ 4.2 Temperature dependence on mass in the critical state $T_{cr}$(M) in the mass range from 2 to $10^5$ $M_{\odot}$ for a rotating model (larger scale).
    \end{subfigure}
\end{figure}

To visualize the effect of rotation on the dependence $S_{cr}(M)$, 
  Fig.\ref{fig:enter-label} also shows the curve $S_{cr}(M)$ for a
non-rotating spherically symmetric star, from \cite{bkp25}. Rotation helps stabilize the star against collapse, so
that, as the rotation rate increases and the flattening
increases, the loss of stability occurs at a lower
entropy, and longer lifespan before collapse takes
place.

 Rapid decline of critical values of temperature and
density of non-rotating stars in the mass region 
 $\lg(M/M_\odot) \sim (2.5\,-\,3)$, ( Figs. 3 and 4), is associated
with the influence of pair production on the stability
of these stars. Rotational stabilization means that pair
production no longer affects stellar stability; this leads
to a smoother dependence of critical parameters on  mass. The stabilizing role of rotation is also visible on
the graph for entropy (Fig. 2), where pairs cease to
influence stability, and the curve $S_{cr}(M)$ turns out to
be smoother.

\section{SUPERMASSIVE ROTATING STARS}

 The formation, evolution, stability, and collapse of
supermassive stars have been the subject of research
for many years \cite{iben,zeld2},
 \cite{h-f} -
\cite{uchida}.
The stability of rotating
supermassive stars was studied in \cite{fow,zeld2, bk67}  within
the framework of post-Newtonian analysis. Rotation
has been shown to significantly enhance the stability
of supermassive stars, where GR effects lead to instability.

For sufficiently massive objects, the equation of
state is dominated by thermal radiation pressure, and
the contribution of gaseous radiation is relatively
small. For pure radiation, the adiabatic index is $\gamma = 4/3$, so that in massive stars the adiabatic index is
close to 4/3. Deviation $\gamma$ from 4/3 is due to the fact
that plasma contributes to the pressure. Due to these
effects, which make a positive contribution to the
energy of the star,  $\gamma$ becomes greater than $4/3$, and the
star can be in stable hydrodynamic equilibrium. Due to
the small difference $\gamma$ from $4/3$ even small GR effects
are enough to significantly affect the stability of the
star.

 We use the method of successive approximations.
First, we find the equilibrium of a rotating star using
Newtonian theory, taking into account only radiation
in energy and neglecting all corrections. Then we take
into account the influence of plasma and the role of
GR. The processes of iron dissociation and neutronization
of matter are unimportant for an equilibrium
supermassive star.

\subsection{Supermassive Rotating Stars with Radiation
Pressure in Newtonian Gravity }

The total energy of a rotating star, in the uniform
density approximation, is given in \eqref{epsilon}.
In the zeroth
approximation, the radiation energy per unit mass is
considered $E_T$, entropy per unit mass $S$, pressure $P$, along the isentropes, at constant values $S$ and $K$, determined by the relations:
\begin{equation}
    E_{T} = \frac{a T^4}{\rho}, \quad S = \frac{4a T^3}{3\rho}, \quad P = \frac{1}{3}a T^4 = K\rho^{4/3}, \quad E_{T} = 3 K \rho^{1/3}, \quad
    \text{where} \quad K = \big (\frac{3}{256 a}\big)^{1/3} S^{4/3}.
    \label{eq:term_functions}
\end{equation}
here a - radiation constant, which is equal to $7.56\cdot 10^{-15}\quad erg \cdot cm^{-3}K^{-4}$.

Equilibrium of a rotating star of a given mass $M$ is
determined by the extremum of the total energy as a
function of density $\rho$ with constant entropy and conserved
total angular momentum. Using the expression
for the total energy from \eqref{epsilon}, without the term with
GR, we write the derivative in the form
\begin{equation}
    \frac{d\varepsilon}{d\rho^{1/3}} = 3 K M - \frac{3}{5}\big(\frac{4\pi}{3}\big)^{1/3}GM^{5/3} g(k)+ \frac{5}{2}(\frac{4\pi}{3})^{2/3}J^2 M^{-5/3}k^{2/3}\rho^{1/3} = 0.
    \label{eq:energy_derivative}
\end{equation}
Taking into account (10) and \eqref{eq5}, the equilibrium
equation will take the form
\begin{equation}
\label{18}
    3 K M - \frac{3}{5}\Big(\frac{4\pi}{3}\Big)^{1/3}GM^{5/3}g(k) + \frac{3}{5}\Big(\frac{4\pi}{3}\Big)^{1/3}GM^{5/3}\frac{f(k)}{k^{2/3}} = 0
\end{equation}
The equilibrium in this case is determined by the connection $K$, $M$,  and $k$  in the form  
\begin{equation}
\label{K_eq}
    K_{eq} = \frac{1}{5}\Big(\frac{4\pi}{3}\Big)^{1/3}GM^{2/3}\Big(g(k) - \frac{f(k)}{k^{2/3}}\Big)= 0.3224 G M^{2/3} \Big(g(k) - \frac{f(k)}{k^{2/3}}\Big).
\end{equation}
For the sphere from expressions \eqref{eq5} and \eqref{eq8} we have $f(k)=0,\,\,g(k)=1$, the mass of a superstar $M$ is
uniquely determined by its entropy $K$, and it is in
indifferent equilibrium.

For a rotating star, from \eqref{eq:term_functions} and \eqref{K_eq} we obtain the
value of the equilibrium entropy depending on $M$  and 
$k$ in the form:
\begin{equation}
    S_{eq} = 4\sqrt 2 \left(\frac{\pi a}{9}\right)^{1/4} 
    \left(\frac{G}{5}\right)^{3/4}M^{1/2} \Big(g(k) - \frac{f(k)}{k^{2/3}}\Big)^{3/4}= 
    7.1205\cdot10^7 \Big( \frac{M}{M_{\odot}} \Big) ^{1/2}\Big(g(k) - \frac{f(k)}{k^{2/3}}\Big)^{3/4}.
    \label{S_eq}
\end{equation}

For a non-rotating spherically symmetric star, the
value of the equilibrium entropy depending on the
mass $M$ has the form
\begin{equation}
    S_{0} =  7.1205\cdot10^7 \Big ( \frac{M}{M_{\odot}} \Big ) ^{1/2}.
    \label{S0}
\end{equation}

Denoting in Eq. \eqref{S_eq} $\lambda(k) = g(k) - \frac{f(k)}{k^{2/3}} $, we rewrite
the value of the equilibrium entropy of a rotating star \eqref{S_eq} through the entropy of a non-rotating star \eqref{S0} in
the form
 \begin{equation}
     S_{eq} = S_{0}\lambda(k)^{3/4}.
     \label{25}
 \end{equation}

\color{black}
Temperature and density are related by the relation
\begin{eqnarray}
    T =\left(\frac{3K}{a}\right)^{1/4}\rho^{1/3} 
    =\left(\frac{3G}{5a}\right)^{1/4}
    \left(\frac{4\pi}{3}\right)^{1/12}
    M^{1/6}\rho^{1/3}\Big(g(k) - \frac{f(k)}{k^{2/3}}\Big)^{1/4} \nonumber\\ =
    1.9183\cdot10^7 \big ( \frac{M}{M_{\odot}} \big ) ^{1/6} \rho^{1/3}\Big(g(k) - \frac{f(k)}{k^{2/3}}\Big)^{1/4}.\qquad\qquad
    \label{eq:T_rho}
\end{eqnarray}

\subsection{Taking into Account the Influence of Plasma}

The influence of plasma was taken into account in \cite{zeld2}, where the contribution of plasma was considered
small compared to the pressure and energy associated
with radiation. Expression for the internal energy of a
matter, corrected for plasma, as a function $(\rho, S)$,  is
written  
\cite{bkp25} in the form ($k_b$ - Boltzmann constant)

\begin{eqnarray}
\label{correct}
  E(\rho,S) = 
\frac{a}{\rho}\big(\frac{3\rho S}{4a}\big)^{4/3} \Bigg[1 -4 k_b\frac{1+Z}{3SAm_p}
   \ln(\frac{3 S}{4a\rho})^{1/2}
   -4\frac{\rm Const}{3S}\Bigg]
  + \frac{3}{2}\frac{k_b(1+Z)}{Am_p}\big(\frac{3\rho S}{4a}\big)^{1/3} 
         \nonumber   
  = \frac{a}{\rho}\Big(\frac{3\rho S}{4a}\Big)^{4/3}
  \\    
\times \Bigg[1-\frac{4k_b}{3SAm_p}
\big\{\ln
[
(\frac{3 S}{4a\rho})^{1/2}
(\frac{A m_p k_b }{2\pi\hbar^2})^{3/2} g A m_p
] 
       \label{eq:E_pl} 
  +Z \ln
[
(\frac{3 S}{4a\rho})^{1/2}
(\frac{m_e k_b }{2\pi\hbar^2})^{3/2} \frac{2 A m_p}{Z}
]  
+\frac{10}{3}(1+Z)
\big\} 
\Bigg] 
\\ 
   + \frac{3}{2}\frac{k_b(1+Z)}{Am_p}\Big(\frac{3\rho S}{4a}\Big)^{1/3}.  \qquad \qquad  
   \nonumber%
 \end{eqnarray}
Here, $g$ is the statistical weight of the nucleus, we also
have

 \begin{equation}
\label{const}
{\rm Const}= \frac{k_b}{Am_p}
\Bigl[\frac{5}{2}(1+Z)+\ln\big[\big(\frac{A m_p k_b }{2\pi\hbar^2} \big)^{3/2} g A m_p\big]+ Z\ln\big[ \big(\frac{m_e k_b }{2\pi\hbar^2} \big)^{3/2} \frac{2 A m_p}{Z} \big] \Bigr]. 
\end{equation}

These expressions are valid where the plasmarelated
corrections are small. Under conditions of
equilibrium of a supermassive star with a mass $M > 10^4 M_{\odot}$ this restriction is met with sufficient
accuracy. 

\subsection{Equilibrium and Stability
of Supermassive Rotating Stars in GR}
The total energy of a rotating homogeneous star is
written as:
\begin{equation}
    \varepsilon = E_T M + \frac{5}{4} \Big(\frac{4\pi}{3}\Big)^{2/3}J^2M^{-5/3}k^{2/3}\rho^{2/3}  -\frac{3}{5} \Big(\frac{4\pi}{3}\Big)^{1/3}GM^{5/3}\rho^{1/3}g(k) - 1.982 \frac{G^2}{c^2}M^{7/3}\rho^{2/3},
\end{equation}

where the internal energy of the star is determined by
the expression $E_T M$, where $E_T$ - specific internal energy,
determined by equation \eqref{correct}. 

The equilibrium of a star is determined by the
equality of the first derivative to zero
  $ \frac{d \varepsilon}{d \rho} =0$ at constant ($M,\,\,S,\,\,J, \,\,k$). 
The critical state where the loss of
stability occurs is determined by the equality of the
second derivative to zero
 $  \frac{d^2 \varepsilon}{d\rho^2} = 0$.
Instead of density
derivatives $\rho$  it is more convenient to take derivatives
with respect to magnitude $\rho^{1/3}$.

Let us first write down the derivatives of the internal
energy of the star, presented in \eqref{eq:E_pl}. The first
derivative has the form

\begin{eqnarray}
\frac{dE(\rho,S)}{d\rho^{1/3}} = a\big(\frac{3 S}{4a}\big)^{4/3} \Bigg[1 -4 k_b\frac{1+Z}{3SAm_p}
   \ln(\frac{3 S}{4a\rho})^{1/2}
   -4\frac{\rm Const}{3S}\Bigg]+{3}\frac{k_b(1+Z)}{Am_p}\big(\frac{3 S}{4a}\big)^{1/3} =
   \nonumber \\
 = \big(\frac{3 S}{4a}\big)^{1/3}\Bigg[\frac{3S}{4}+k_b\frac{1+Z}{Am_p}
  \Big(3-\frac{1}{2}\ln\frac{3S}{4a\rho}\Big)
  -{\rm Const}\Bigg]
  \label{der1_E_T}
  \end{eqnarray}       
The second derivative is defined as

\begin{equation}
    \frac{d^2 E(\rho,S)}{(d \rho^{1/3})^2} = \frac{3}{2}\frac{k_b(1+Z)}{A m_p}\Big(\frac{3S}{4a\rho}\Big)^{1/3}.
    \label{der2_E_T}
\end{equation}

Taking into account \eqref{der1_E_T} and \eqref{der2_E_T} the equations of
equilibrium and stability are written as:

\begin{eqnarray}
 \frac{d\varepsilon}{d\rho^{1/3}}=\big(\frac{3 S}{4a}
\big)^{1/3} \Bigg[\frac{3S}{4}+k_b\frac{1+Z}{Am_p}
  \Big(3-\frac{1}{2}\ln\frac{3S}{4a\rho}\Big)
  -{\rm Const}\Bigg]M + \qquad \\ \nonumber
 +\frac{5}{2}\Big(\frac{4\pi}{3}\Big)^{2/3}J^2 M^{-5/3}
 k^{2/3}\rho^{1/3}  -\frac{3}{5} \Big(\frac{4\pi}{3}
 \Big)^{1/3}GM^{5/3}g(k) -3.964\frac{G^2}{c^2}M^{7/3}
 \rho^{1/3}=0,
\end{eqnarray}

\begin{equation}
    \frac{d^2\varepsilon}{(d\rho^{1/3})^2} = \frac{3}{2}\frac{k_b(1+Z)}{A m_p}\Big(\frac{3S}{4a\rho}\Big)^{1/3}M + \frac{5}{2}\Big(\frac{4\pi}{3}\Big)^{2/3}J^2M^{-5/3}k^{2/3} - 3.964\frac{G^2}{c^2}M^{7/3} = 0.
    \end{equation}
Substituting instead $J^2$ Eq. \eqref{J}, taking into
account Eq.\eqref{eq5}, we obtain an unambiguous relationship
between the density of a star and its mass in a critical
state:

\begin{equation}
    \rho_{cr} = \Bigg( \frac{\frac{3}{2}\frac{k_b}{\mu m_p} \Big( \frac{3S_{cr}}{4a}\Big)^{1/3} + \frac{3}{5}G \Big( \frac{4\pi}{3}\Big)^{1/3}M^{2/3}\frac{f(k)}{k^{2/3}}}{3.964\frac{G^2}{c^2}M^{4/3}}\Bigg)^3
\end{equation}

Using Eq. \eqref{25}, which relates the entropy of a rotating
and static star, we obtain
\begin{equation}
    \rho_{cr} = \Bigg( \frac{\frac{3}{2}\frac{k_b}{\mu m_p} \Big( \frac{3S_{0}}{4a}\Big)^{1/3}\lambda(k)^{1/4} + \frac{3}{5}G \Big( \frac{4\pi}{3}\Big)^{1/3}M^{2/3}\frac{f(k)}{k^{2/3}}}{3.964\frac{G^2}{c^2}M^{4/3}}\Bigg)^3.
    \label{34}
\end{equation}

The density of a supermassive homogeneous non-rotating
star in a critical state was found in our work \cite{bkp}, it is determined by the equation
\begin{equation}
    \rho_0 =  \Bigg( \frac{\frac{3}{2}\frac{k_b}{\mu m_p} \Big( \frac{3S_0}{4a}\Big)^{1/3}}{3.964\frac{G^2}{c^2}M^{4/3}} \Bigg)^3 = 1.13 \cdot 10^{17} \frac{1}{\mu^{3}} \Big(\frac{M}{M_{\odot}}\Big)^{-7/2} \frac{\text{g}}{\text{cm}^3}
    \label{rho0}
\end{equation}

Taking into account \eqref{rho0} in \eqref{34}, we obtain the dependence
of the critical density of a rotating star in the
form

\begin{equation}
    \rho_{cr} =  1.13 \cdot 10^{17} \frac{1}{\mu^{3}} \Big(\frac{M}{M_{\odot}}\Big)^{-7/2} \Bigg(\lambda(k)^{1/4} + \frac{\frac{3}{5}G \Big( \frac{4\pi}{3}\Big)^{1/3}M^{2/3}\frac{f(k)}{k^{2/3}} }{\frac{3}{2}\frac{k_b}{\mu m_p} \Big( \frac{3S_{0}}{4a}\Big)^{1/3}}\Bigg)^3
    \label{35}
\end{equation}

Having calculated all the coefficients, we obtain the
dependence of the critical density on $M, k$ in the form

\begin{equation}
    \rho_{cr} = 1.13 \cdot 10^{17} \frac{1}{\mu^{3}} \Big(\frac{M}{M_{\odot}}\Big)^{-7/2} \Bigg(\lambda(k)^{1/4} + 0.428\mu\frac{f(k)}{k^{2/3}}\sqrt{\frac{M}{M_{\odot}}}\Bigg)^3
\label{rho_cr}
\end{equation}

The critical temperature is determined from
expression \eqref{eq:T_rho}, by substituting \eqref{rho_cr} and is written as
\begin{equation}
    T_{cr} =  9.27 \cdot 10^{12} \frac{1}{\mu} \Big(\frac{M}{M_{\odot}}\Big)^{-1}\Bigg(\lambda(k)^{1/2} + 0.428\mu\frac{f(k)}{k^{2/3}}\lambda(k)^{1/4}\sqrt{\frac{M}{M_{\odot}}}\Bigg)
\label{T_cr}
\end{equation}

To build a dependency $S_{cr}(M)$ in the mass range
from $\sim 10^4 M_{\odot}$we can use the relationship between the
critical entropy and the mass of a star uniquely determined
by Eq. \eqref{S_cr}, taking $\mu = 56/27$ (iron).

\begin{equation}
\label{S_cr}
    S_{cr} =
    7.1205\cdot10^7 \big ( \frac{M}{M_{\odot}} \big ) ^{1/2}\Big(g(k) - \frac{f(k)}{k^{2/3}}\Big)^{3/4}.
\end{equation}
 
\subsection{Lifetime of a Supermassive Star}

In supermassive stars with masses exceeding $10^6 M_{\odot}$, in equilibrium the temperature
at which thermonuclear combustion begins is not
reached. A supermassive star evolves quasi-statically from an initial state with a total energy close to zero to
a critical configuration with $ E_{cr}$, emitting with
Eddington luminosity. Therefore, when estimating the
lifetime of a supermassive star, the small value of the
initial energy is neglected \cite{zeld2, fowler, bk67 }. The luminosity
of such a star occurs due to the release of gravitational
energy during compression, up to the point of loss of
stability. We write the total energy of a supermassive
star as:

\begin{equation}
    \varepsilon = AM\rho^{1/3} + CM\rho^{1/3} ln(\rho) - BM^{5/3}\rho^{1/3} - DM^{7/3}\rho^{2/3} + FM^{-5/3}\rho^{2/3}
    \label{eq:energy}
\end{equation}
The following notations are introduced here : 
\begin{eqnarray*}
    A = a\Big( \frac{3S}{4a}\Big)^{4/3} \Big[1 - \frac{4k_b}{3S\mu m_p} ln \Big(\frac{3S}{4a} \Big)^{1/2}  -\frac{4Const}{3S}\Big] + \frac{3}{2}\frac{k_b}{\mu m_p}\Big( \frac{3S}{4a} \Big)^{1/3}, \\ 
    C = a\Big( \frac{3S}{4a} \Big)^{4/3} \frac{2 k_b}{3S\mu m_p}, \quad
    B = \frac{3}{5} \Big(\frac{4\pi}{3} \Big)^{1/3} G g(k), \quad D = 1.982\frac{G^2}{c^2}, \quad F = \frac{5}{4}\Big(\frac{4\pi}{3}\Big)^{2/3}k^{2/3}J^2. 
\end{eqnarray*}
\noindent The equilibrium state is determined by the equation $d\varepsilon/d\rho^{1/3} = 0$, at constant $M, S, J, k$ :
\begin{equation}
    \frac{d\varepsilon}{d\rho^{1/3}} = AM + CM ln(\rho) + 3CM  - BM^{5/3} - 2DM^{7/3}\rho^{1/3} + 2FM^{-5/3}\rho^{1/3} = 0 
    \label{eq:der1}
\end{equation}
Substituting \eqref{eq:der1}  into \eqref{eq:energy}, we obtain an expression for
the total energy of a star in an equilibrium state:

\begin{equation}
    \varepsilon_{eq} = -3CM\rho^{1/3} + DM^{7/3}\rho^{2/3} - FM^{-5/3}\rho^{2/3}
    \label{E_eq}
\end{equation}
The loss of stability of the star occurs at the point
where $d^2\varepsilon/(d\rho^{1/3})^2 = 0$. Differentiating Eq. \eqref{eq:der1}, we
obtain:

\begin{equation}
    \frac{d^2\varepsilon}{(d\rho^{1/3})^2} =   \frac{3CM}{\rho^{1/3}}  - 2DM^{7/3} + 2FM^{-5/3} = 0 
    \label{eq:der2}
\end{equation}
Substituting Eq. \eqref{eq:der2} into (42),
we obtain the value of
the total energy at the point of loss of stability

\begin{equation}
    \varepsilon_{cr} = -\frac{3}{2}CM\rho_{cr}^{1/3}
    \label{E_cr_from_C}
\end{equation}
Substituting the constant and the value of the critical
density \eqref{rho_cr} in Eq. \eqref{E_cr_from_C}, we obtain:
\begin{equation}
    \varepsilon_{{cr}} = -\frac{1.156 \cdot 10^{54}}{\mu^2} \Big( \lambda(k)^{1/4} + 0.428\mu\frac{f(k)}{k^{2/3}}\sqrt{\frac{M}{M_{\odot}}} \Big)
\label{ecrrot}
\end{equation}
At $k=1$, from Eq. \eqref{ecrrot} we obtain an expression
for the energy of a non-rotating supermassive star in a
critical state in the form
 
\begin{equation}
    \varepsilon_{0} = - 1.156\cdot 10^{54} \frac{1}{\mu^2}, \quad\text{erg}
\end{equation}
The luminosity of a supermassive star is determined by
its mass and is very close to the Eddington critical
luminosity:

\begin{equation}
    L_E = \frac{4\pi c G M}{\kappa} = 1.3\cdot 10^{38}\frac{M}{M_{\odot}}, \quad \text{erg/s}
    \label{eq:luminosity}
\end{equation}
    The evolution time of a star is determined by the
formula 

\begin{equation}
    t =  - \frac{\varepsilon_{cr}}{L} = 2.82 \cdot 10^{8} \mu^{-2} \Big( \frac{M}{M_{\odot}}\Big)^{-1} \Big( \lambda(k)^{1/4} + 0.428\mu\frac{f(k)}{k^{2/3}}\sqrt{\frac{M}{M_{\odot}}} \Big) \quad \text{year}
\end{equation}
Using the flatness value $k = 0.668$, corresponding to
the polytropic index $n = 3$,the lifetime of a rotating
supermassive star is rewritten as:

\begin{equation}
     t =   2.82 \cdot 10^{8} \mu^{-2} \Big( \frac{M}{M_{\odot}}\Big)^{-1} \Big( 0.94 + 0.08\mu\sqrt{\frac{M}{M_{\odot}}} \Big) \quad \text{year}
\end{equation}
Thus, rotation can increase the lifetime of a star before
it collapses without any mass loss, by a factor of $\sim$(100 - 1000) for the masses $M\sim (10^6\,-\,10^8)$ solar, respectively.
As shown in \cite{bk67}, a significant time before the
collapse the star can exist in the state of a static core
with an outflow of mass in the equatorial plane.  

\section{CONCLUSIONS}
In this paper, we consider models of stars with uniform
density, having the shape of rigidly rotating
spheroids. Using the variational principle, equilibrium
equations and the stability condition for a homogeneous
rigid-body rotating star are obtained. Using the
equation of state \cite{nadezhin,bk,bkp} curves $M(\rho)$ were constructed  for different isentropes with the flattening
parameter $k = 0.668$, which corresponds to the
boundary of the beginning of the outflow of matter
from the equator for polytropic models with $n=3$ \cite{james}.The maxima of these curves determine the points of
loss of stability of stars of a given shape in the range of
masses $2 < \frac{M}{M_{\odot}} < 10^5$.  Critical parameters are shown
in Table 2. For this flattening index, the dependences
of critical entropy, density and temperature on mass $S_{cr}(M), \rho_{cr}(M), T_{cr}(M)$ were found. Comparing the
critical parameters of a star at $k = 0.668$ with a spherically symmetric non-rotating homogeneous model, it
is concluded that rotation stabilizes the star, so that the
maximum mass of a rotating star can increase by  $\sim 1.1 - 2.2$ times compared to the mass of a non-rotating
star in a critical state with the same entropy (Fig.
2).

For supermassive stars, $M > 10^4 M_{\odot}$ analytical
formulas were found for the dependence
of critical density, entropy and temperature on mass, and are
presented in formulas \eqref{rho_cr} - \eqref{S_cr}. Estimates have been
made for the lifetime of a rigidly rotating supermassive
star before the onset of collapse. For low-mass
stars, the lifetime of a star does not depend much on
rotation, unlike high-mass stars, where rotation plays
a significant role and can significantly increase the
lifetime of a star.


\newpage
\begin{thebibliography}{}
\bibitem{stoner}  E.C. Stoner , London, Edinburgh Dublin Philos. Mag.J. Sci.: Ser. 7 {\bf 9} (60), 944 (1930).

\bibitem{chandra1} S. Chandrasekhar, Astrophys. J., {\bf 74}, 81 (1931).
\bibitem{mestel}  L. Mestel, 
Stellar Structure, vol. 8 - Stars and Stellar Systems,  pp. 297-326;  L.H. Aller and D. B. McLaughlin (Eds).  Chicago Univ. Press (1965) 

\bibitem{hartle} J. B. Hartle and D. H. Sharp, Phys. Rev. Letters {\bf 15}, 909 (1965)
\bibitem{anand} S. P. S. Anand, Proc . Natl. Acad. Sci. U.S. {\bf 54}, 23 (1965)
  \bibitem{james} R. James,  Astrophysical Journal, {\bf 140}, p.552 (1964)
\bibitem{roxburg} I.W . Roxburgh, B.R. Durney, ZeitschriftfrAstrophysik, {\bf 64}, 504 (1966)
\bibitem{geroyannis} V. S. Geroyannis, A. A. Hadjopoulos,  Astrophys. J. Suppl. Ser., {\bf 70}, 661 (1989)
\bibitem{ruffini} K. Boshkayev, J. Rueda, R. Ruffini, Int. J. of Mod. Phys. E,  {\bf 20},   136-140 (2011)
\bibitem{boshkaev} K. Boshkayev,  O. Luongo, M. Muccino, H. Queve, International Journal of Mathematics and Physics, {\bf 12}, 61 (2021) 
\bibitem{ostriker1} J. P. Ostriker,  P. Bodenheimer, Astrophys. J., {\bf 151}, 1089 (1968)
\bibitem{ostriker2} J. P. Ostriker,  J. L. Tassoul,  Astrophys. J., {\bf 155}, 987 (1969)
\bibitem{ostriker3} J.L. Tassoul, J.P. Ostriker, Astron.Astrophys., {\bf 4}, 423 (1970)
\bibitem{durisen} R. H. Durisen,  Astrophys. J., {\bf 199}, 179 (1975)
\bibitem{wilson} J. R. Wilson, ApJ, {\bf 176}, 195 (1972)
\bibitem{bonazzola} S. Bonazzola, J. Schneider, ApJ, {\bf 191}, 273 (1974)
\bibitem{butterworth} I.M. Butterworth, ApJ, {\bf 204}, 561 (1976)
\bibitem{ipser} J. F. Friedmen, J. R. Ipser, L. Parker, ApJ, {\bf 304}, 115 (1986)
\bibitem{eriguchi} H. Komatsu, Y. Eriguchi, I. Hachisu, MNRAS, {\bf 237}, 355 (1989)

  \bibitem{CST1} G. B. Cook, S. L. Shapiro,   S. A. Teukolsky, ApJ, {\bf 398}, 203  (1992)
  \bibitem{CST2} G. B. Cook, S. L. Shapiro,   S. A. Teukolsky , ApJ, {\bf 422}, 227 (1994a)

  \bibitem{CST3} G. B. Cook, S. L. Shapiro,   S. A. Teukolsky, ApJ,  ApJ, {\bf 424}, 823, (1994b)
  
\bibitem{BSS} T. W. Baumgarte,  S. L. Shapiro,   M. Shibata,  ApJ, {\bf 528}, L29 (2000) 
\bibitem{bk98} G. S. Bisnovatyi-Kogan, A. V. Dorodnitsyn, Gravitation and Cosmology {\bf 4}(3), 174 (1998)

    \bibitem{nadezhin} V. S. Imshennik and D. K. Nadezhin, Soviet Astronomy, {\bf 9}, 896 (1966)
 

\bibitem{bk} G. S. Bisnovatyi-Kogan and Ya. M. Kazhdan, Astron.
Zhurn. , {\bf 43}, 761 (1966)
 

  \bibitem{bkp25} G. S. Bisnovatyi-Kogan and E. A. Patraman, Astron.
Rep. {\bf 69}, 563 (2025) 
 
  \bibitem{tassoul} J-L. Tassoul  , Theory of Rotating Stars, Princepton, NJ: Princeton University Press, (1978)

 \bibitem{landau} L. D. Landau and E. M. Lifshchits, Field Theory
(Fizmatgiz, Moscow, 2001). [in Russian].

\bibitem{chandrasekhar} S. Chandrasekar, Introduction to the Theory of Stellar
Structure (Izd-vo Inostr. Literatury, Moscow, 1950) [in
Russian].

 \bibitem{eqfig}  S. Chandrasekar, Ellipsoidal Figures of Equilibrium
(MIR, Moscow, 1973) [in Russian].



 \bibitem{bkp} G. S. Bisnovatyi-Kogan and E. A. Patraman, Astrofizika {\bf 64}, 551 (2021)

\bibitem{zeld2}  Ya. B. Zeldovich and I. D. Novikov, Sov. Phys. Usp. {\bf 8}, 522–577, (1966)
 
 \bibitem{kosmog} Ya. B. Zeldovich, in Questions of Cosmogony (Academy
of Sciences of the USSR, Moscow, 1963), {\bf 9}, 157
[in Russian].

\bibitem{bk67} G. S. Bisnovatyi-Kogan, Y.B. Zeldovich, I.D. Novikov,  SovietAst., {\bf 11}, 419 (1967)


\bibitem{iben} I. Iben Jr. ApJ, {\bf 138},1090 (1963)

\bibitem{h-f} F. Hoyle , W.A. Fowler, MNRAS, {\bf 125}, 169 (1963)


\bibitem{fow}  W.A. Fowler,
Transactions of the IAU, {\bf 12B}, p. 581 (1966)

\bibitem{fowler} W.A. Fowler, ApJ, {\bf 144}, 180 (1966)


\bibitem{wagoner} R. V. Wagoner,   ARA A, {\bf 7}, 553 (1969)
\bibitem{fuller} G.M. Fuller, S.E. Woosley, T.A. Weaver, ApJ, {\bf 307}, 675 (1986)

\bibitem{sb}
M. Saijo, T W. Baumgarte, S.L. Shapiro, and M. Shibata
 ApJ, {\bf 569} 349  {2002}
 
\bibitem{uchida} M. Shibata, H. Uchida, Y.-i. Sekiguchi,  ApJ, {\bf 818}, 157 (2016)

\end{thebibliography}
\end{document}